\pdfoutput=1
\documentclass[letterpaper,journal]{IEEEtran}
\usepackage{array}
\usepackage{textcomp}
\usepackage{url}
\usepackage{graphicx}
\usepackage{cite}

\usepackage{booktabs}
\usepackage{tabularx}
\usepackage{threeparttable}
\usepackage[table]{xcolor}

\newcommand{\rowrule}{%
  \arrayrulecolor{black!25}%
  \specialrule{0.20pt}{0.8pt}{0.8pt}%
  \arrayrulecolor{black}%
}

\newcolumntype{L}[1]{>{\raggedright\arraybackslash}p{#1}}
\newcolumntype{Y}{>{\raggedright\arraybackslash}X}

\begin{document}

\title{FPGA-Accelerated Channel Emulation for End-to-End Wireless Digital Twins: From Ray-Traced CIRs to Live 5G KPIs}

\author{Tetsuya~Iye,
        Kazuya~Ohira,
        Shohei~Takaya,
        Haruki~Osaki,
        Eisaku~Sato,
        Masaya~Sakamoto,
        Shinichiro~Kataoka,
        Kazuki~Maruta,~\IEEEmembership{Senior~Member,~IEEE}
        and~Jin~Nakazato,~\IEEEmembership{Member,~IEEE}%
\thanks{This work has been submitted to the IEEE for possible publication. Copyright may be transferred without notice, after which this version may no longer be accessible.}%
\thanks{This work was supported in part by the Ministry of Internal Affairs and Communications, Japan, through the Fundamental Technologies for Sustainable Efficient Radio Wave Use R\&D Project (FORWARD) (JPMI240310001) and the Research and Development for the Expansion of Radio Wave Resources (JPJ000254).}%
\thanks{T.~Iye, K.~Ohira, S.~Takaya, H.~Osaki, E.~Sato, M.~Sakamoto, and S.~Kataoka are with Kozo Keikaku Engineering Inc., Tokyo, Japan (e-mail: tetsuya-iye@kke.co.jp).}%
\thanks{K.~Maruta and J.~Nakazato are with the Department of Electrical Engineering, Graduate School of Engineering, Tokyo University of Science, Tokyo, Japan.}%
}

\markboth{Preprint}%
{Iye \MakeLowercase{\textit{et al.}}: FPGA-Accelerated Channel Emulation for End-to-End Wireless Digital Twins}

\maketitle

\begin{abstract}
We built a hardware-in-the-loop wireless digital twin that replays ray-traced channels on a live 5G link without modifying the base station or user equipment software. Our external emulator, RFDiorama, uses a field-programmable gate array (FPGA) to convolve uplink and downlink signals with time-varying channel impulse responses (CIRs). With the FPGA, we shortened the CIR update interval from 100~ms to 200~{\textmu}s to capture rapid phase changes due to vehicle motion. As a case study, we modeled a bus blocking the direct path to a vehicle at Tokyo's Shibuya Scramble Crossing. We tested each configuration ten times on 100-MHz links in frequency ranges 1 and 2 (FR1 and FR2), using an intermediate frequency for FR2. In FR2, the modeled path gain fell more than 20~dB below its preblockage level for about 1~s with both beam steering strategies. With vehicle-position steering, the base station reported 7--10~s without synchronization in every replay. With idealized strongest-path steering, only two replays showed a loss of synchronization lasting at least 3~s. With that strategy, median received power had nearly recovered while the median downlink rate was still about one tenth of its preblockage value. The end-to-end test showed that received power alone can overstate link recovery.
\end{abstract}

\begin{IEEEkeywords}
5G New Radio, beam steering, channel emulation, field-programmable gate arrays, hardware-in-the-loop testing, OpenAirInterface, ray tracing, software-defined radio, wireless digital twins.
\end{IEEEkeywords}

\section{Introduction}

\IEEEPARstart{A}{t} a busy intersection, a passing bus can briefly block the line of sight between a base station and a vehicle. After the bus passes, received power may recover while the data rate remains low. Testing how a fifth-generation (5G) link recovers under different beam steering strategies requires repeating the same encounter. In a field trial, even small changes in vehicle positions or arrival times alter the available propagation paths.

\begin{figure}[!t]
\centering
\includegraphics[width=\columnwidth]{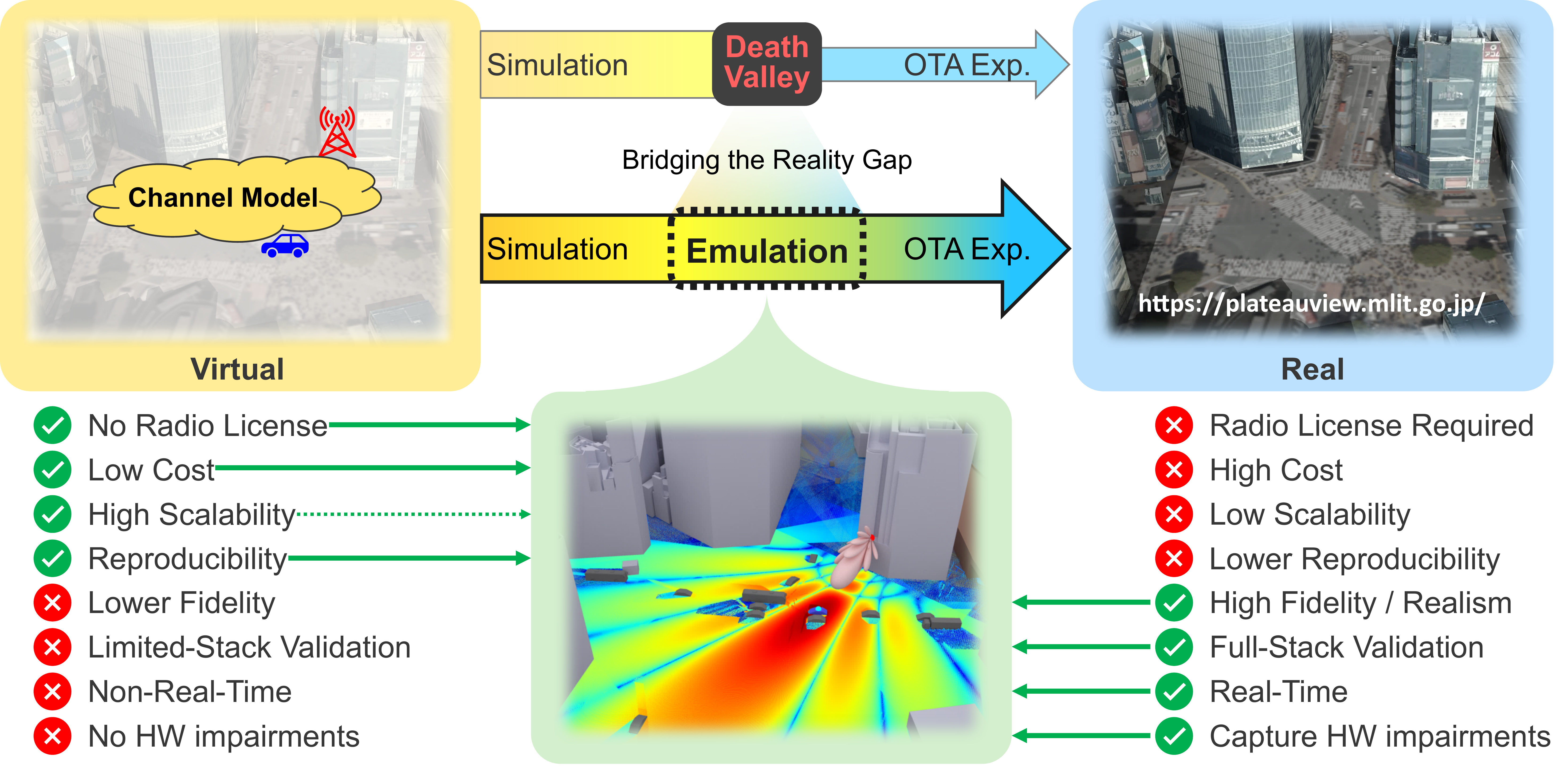}
\caption{HIL channel emulation allows engineers to replay a simulated traffic event on physical radios before an over-the-air (OTA) field trial.}
\label{fig1}
\end{figure}

A wireless digital twin (WDT) can reproduce the propagation conditions along a vehicle's route. In a hardware-in-the-loop (HIL) test, a channel emulator applies the modeled conditions to signals exchanged by physical radios running a live protocol stack~\cite{colosseum} as shown in Fig.~\ref{fig1}. Each replay presents the radios with the same channel, but scheduling decisions and retransmissions can vary between runs.

Access to the radios often determines where to insert a channel emulator. Software implementations can filter in-phase and quadrature (I/Q) samples inside the radio stack. When commercial off-the-shelf (COTS) user equipment (UE) does not expose these samples, an external emulator can process the radio-frequency (RF) signals exchanged between the UE and the 5G base station, or next-generation Node B (gNB).

Our earlier Open Wireless Digital Twin (OWDT)~\cite{OWDT} combined the open-source OpenAirInterface (OAI) 5G stack~\cite{oai} with Sionna RT~\cite{sionnaRT}. General-purpose central processing units (CPUs) applied the channel impulse response (CIR) to the baseband signal inside OAI. The CIR was updated every 100~ms. At 28~GHz, a vehicle traveling at 40~km/h can produce a Doppler shift of about 1~kHz on the direct path alone. A 100-ms update interval cannot resolve the resulting phase changes.

Table~\ref{table:hil} compares these approaches. The Sionna Research Kit processes I/Q samples on a graphics processing unit (GPU) within OAI~\cite{sionna-rk}. OpenAirLink implements a finite impulse response filter on the field-programmable gate array (FPGA) of an external software-defined radio (SDR)~\cite{OpenAirLink}. Colosseum and CaST support large networks and scenarios derived from ray tracing (RT)~\cite{colosseum,CaST}. Japan's National Institute of Information and Communications Technology (NICT) designed its Wireless Emulator for physical radios and up to 10,000 virtual nodes. Matsumura \emph{et al.}~\cite{WE2} tested a 5G downlink with two- and three-path profiles on its physical link emulator.

\begin{table*}[!t]
\caption{Channel emulation for 5G waveform and live-link tests.}
\label{table:hil}
\centering
\begin{threeparttable}
\scriptsize
\setlength{\tabcolsep}{3.0pt}
\renewcommand{\arraystretch}{1.18}
\begin{tabularx}{\textwidth}{@{}L{2.4cm}L{2.75cm}L{3.3cm}L{2.65cm}L{2.3cm}Y@{}}
\toprule
\textbf{System} & \textbf{Processing and placement} & \textbf{5G configuration} & \textbf{Scale / taps} & \textbf{Channel dynamics} & \textbf{Primary use} \\
\midrule
RFDiorama (this work) & FPGA, external RF path & FR1 n77 and FR2 n257 (2.65-GHz IF for FR2), 100~MHz SISO & 8 directional links;\newline 24 complex taps/link & 200-{\textmu}s CIR updates & Site-specific mobility and blockage \\
\rowrule
xCHEM~\cite{xCHEM} & FPGA, external RF path & OAI with commercial UE; band and bandwidth not reported & 6 directional links;\newline 16 complex taps/link & FPGA coefficient updates every 260.4~ns & Channel accuracy and link adaptation \\
\rowrule
OpenAirLink~\cite{OpenAirLink} & FPGA, external RF path & FR1, up to 120~MHz & 2 directional links (UL/DL); 42 taps & 1-ms updates & Repeatable SDR channel tests \\
\rowrule
Colosseum/CaST \cite{colosseum,CaST} & FPGA, external RF path & FR1, up to 80~MHz & Up to 128 SDR nodes, 4 active paths/link & 1-ms scenario updates & Automated experiments with many radios \\
\rowrule
NICT Wireless Emulator~\cite{WE2} & FPGA, external RF path & FR1, 100~MHz & Designed for thousands of virtual nodes; 6 taps/link & Two- and three-path test profiles & Experiments with physical and virtual radios \\
\rowrule
Sionna Research Kit~\cite{sionna-rk} & GPU, OAI I/Q stream & FR1 n78, 40~MHz in published examples & SISO, 48 taps in an example configuration & File replay or ZeroMQ streaming & GPU-based radio access network experiments \\
\rowrule
OWDT~\cite{OWDT} & CPU, OAI I/Q stream & FR1 n77, 40~MHz & SISO, up to 28 taps & 100-ms CIR updates & End-to-end mobility emulation on CPUs \\
\rowrule
Kyoto University Wireless Emulator~\cite{KyotoV2X} & Commercial fading emulator, external RF path & V2X 5.25~GHz, 100~MHz & One fixed TX, one mobile RX & Ray-traced CIRs & V2X validation against field measurements \\
\bottomrule
\end{tabularx}
\begin{tablenotes}[flushleft]
\scriptsize
\item[] A directional link connects one transmit port to one receive port. We tested all eight RFDiorama links on the FPGA and used one downlink (DL) and one uplink (UL) for live 5G. SISO denotes single-input single-output. CU, DU, and RU refer to the central, distributed, and radio units.
\end{tablenotes}
\end{threeparttable}
\end{table*}

In xCHEM~\cite{xCHEM}, an FPGA on the USRP X410 rotates complex tap coefficients to synthesize Doppler shifts between CIR snapshots. The authors measured delay, attenuation, and Doppler errors and tested link adaptation by varying path loss.

In a vehicle-to-everything (V2X) study, Goto \emph{et al.}~\cite{KyotoV2X} replayed ray-traced channels for two routes through an intersection and compared received power, delay spread, and block error rate with field measurements.

We built RFDiorama on the USRP X410 to study how beam steering affects recovery from blockage on a live 5G link. Moving OWDT's real-time convolution from the OAI host to the FPGA lets us replay site-specific CIRs without modifying either radio's software.

We chose 24 taps per link to fit the available FPGA resources and a 200-{\textmu}s update interval to capture the expected Doppler shifts. We replayed the same bus crossing on a live 5G New Radio (NR) link in frequency ranges 1 and 2 (FR1 and FR2), with the FR2 waveform carried at an intermediate frequency (IF). In FR2, we compared UE-position beam steering with idealized strongest-path beam steering. For each strategy, we measured how often the link lost synchronization and how long each interruption lasted.

\section{Architecture and Design Rationale}

\subsection{From a Traffic Scenario to an RF Signal}

\begin{figure}[!t]
\centering
\includegraphics[width=\columnwidth]{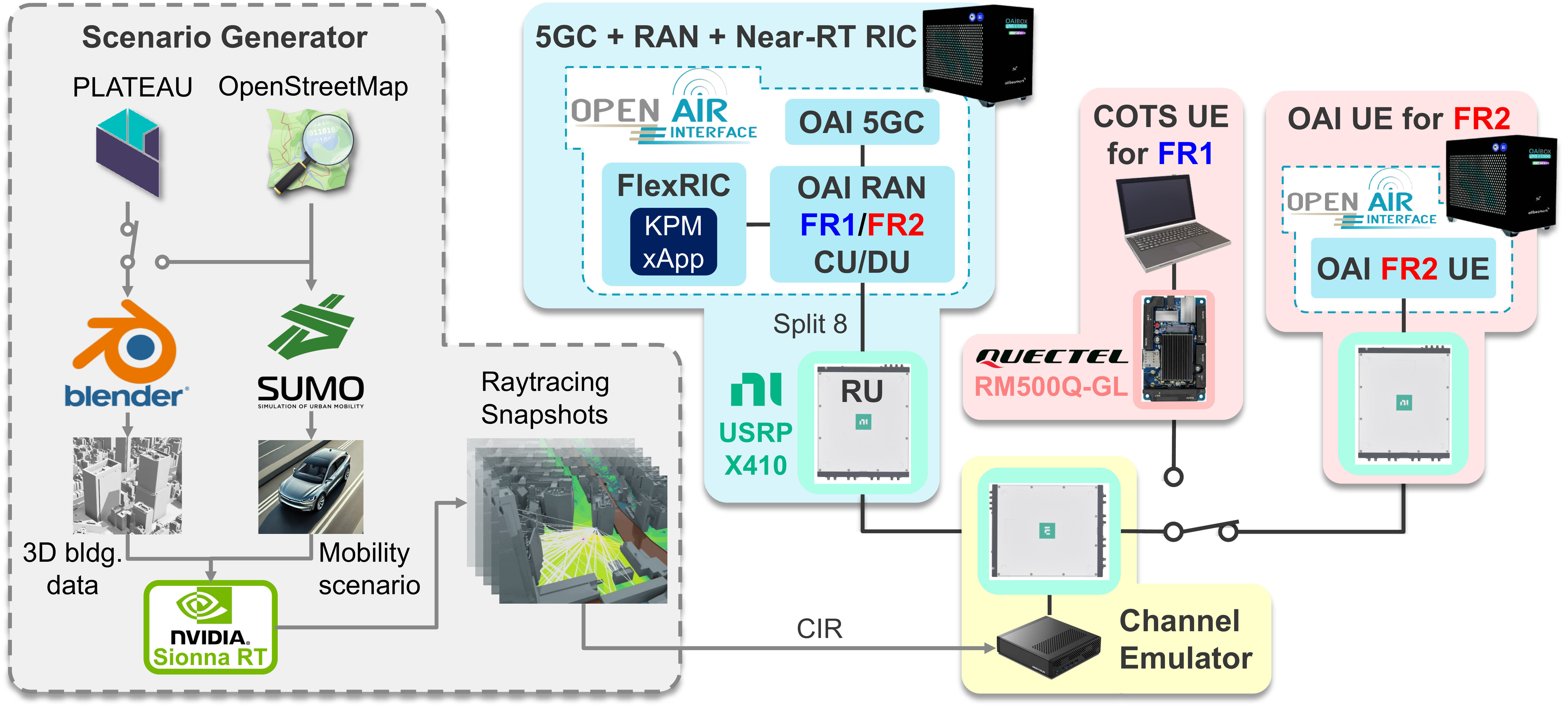}
\caption{The scenario generator supplies CIRs to an external channel emulator. The OAI gNB connects through the emulator to a COTS UE in FR1 or an OAI UE at IF in FR2. The emulator applies time-varying CIRs in both directions.}
\label{fig2}
\end{figure}

We generated trajectories for multiple vehicles by importing the OpenStreetMap road network into the Simulation of Urban MObility (SUMO) traffic simulator~\cite{sumo}. For building geometry, we used detailed three-dimensional models from Japan's PLATEAU project~\cite{plateau}. In this study, we used Sionna RT to combine these inputs and calculate propagation paths between the gNB and the moving UE as illustrated in Fig.~\ref{fig2}. The emulator can also accept CIRs in this format from other RT engines.

During replay, RFDiorama supplies delays and complex coefficients to a tapped delay line (TDL) in the FPGA at each scheduled update. For each incoming sample, the TDL weights delayed copies of the complex baseband signal and sums them to form the output. The weights and delays change as the vehicles move.

The live network included an OAI gNB, a 5G core, a UE, and the FlexRIC near-real-time radio access network intelligent controller~\cite{FlexRIC}. For FR1, we connected the gNB's SDR by cable through RFDiorama to a COTS UE module. For FR2, we used the OAI UE with a separate USRP X410. We modeled propagation at 27.94368~GHz and passed the NR waveform through the emulator at 2.65~GHz, within the tuning range of the radios.

\begin{figure*}[!t]
\centering
\includegraphics[width=\textwidth]{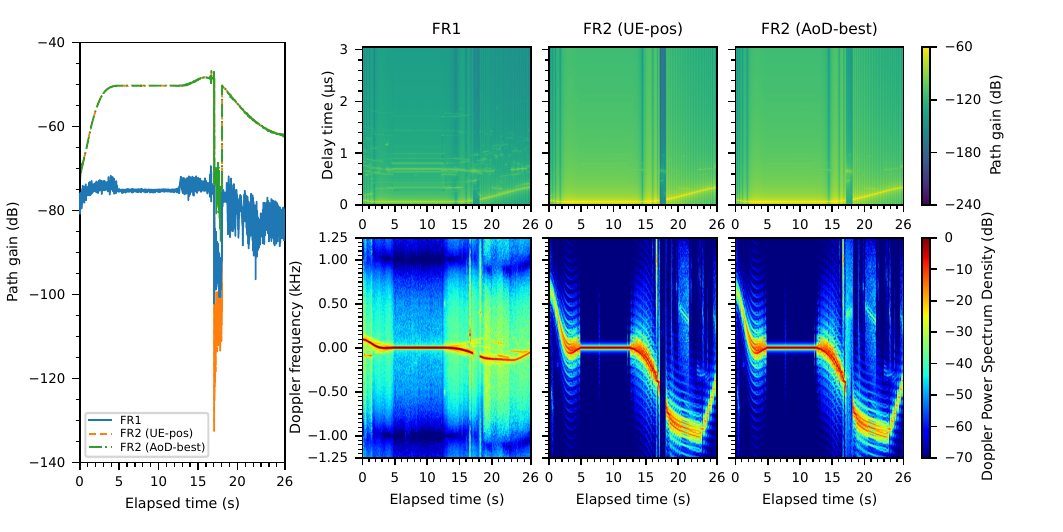}
\caption{Ray-traced channels for the 26-s drive through Shibuya. The left panel compares total path gain. The upper and lower panels on the right show the power delay profiles and Doppler spectra, respectively. The bus crosses the direct path near 17~s.}
\label{fig3}
\end{figure*}

\subsection{Offline Ray Tracing and Real-Time Convolution}

We ran RT offline on a GPU to compute ray--surface intersections in parallel.

During replay, the emulator must sustain a continuous I/Q stream. At the 122.88~MS/s sample rate used for our 100-MHz NR links, successive samples are 8.14~ns apart. To maintain this rate, a GPU implementation must account for data transfers, buffering, and variation in kernel launch times.

In RFDiorama, a pipelined filter on the SDR's FPGA performs the convolution without a round trip to the host. After an initial pipeline delay, the filter produces output samples at the input rate.

The FPGA design for bidirectional $2\times2$ multiple-input multiple-output (MIMO) operation supports eight directional links, four in each direction. We verified all eight links with 24 complex taps per link, for a total of 192 taps. The live 5G tests used one gNB and one UE in a bidirectional single-input single-output (SISO) configuration with 100~MHz of bandwidth and 24 taps per direction.

\subsection{Selecting 24 of 376 Delay Taps}

We converted ray-traced delays and complex amplitudes into discrete CIRs on an 8.14-ns delay grid. At 122.88~MS/s, Sionna's default maximum delay spread of 3~{\textmu}s spans 368.64 samples. Its rule for the upper delay index rounds this value up to 369 and adds six~\cite{sionnaTimeDomain}. We set the lower index to zero, giving 376 taps indexed from 0 to 375.

At each update, we retained the 24 coefficients with the largest magnitudes and their original delay indices. We summed the squared magnitudes over all retained taps and updates, then divided by the corresponding sum for the full CIRs. The retained energy was 99.2\,\% in FR1 and 99.7\,\% for each FR2 beam steering strategy. The dominant components of the Doppler spectra calculated from the full and reduced CIRs also agreed closely. Both checks quantify the effect of tap selection at the emulator input. 

\subsection{Choosing a 200-{\textmu}s Update Interval}

The sample spacing sets the delay grid. The CIR update interval determines the range of Doppler fading the emulator can represent. At 28~GHz, with a stationary transmitter and a receiver moving at 40~km/h, the motion of a reflector can change the lengths of both segments of a reflected path, producing Doppler shifts of up to about 2.1~kHz in the geometry considered here.

We traced paths at 1-ms intervals throughout the 26-s drive. Using only these 26,000 snapshots would alias Doppler components above 500~Hz. Within each millisecond, we therefore advanced each path's phase according to its Doppler shift to produce five CIRs at 200-{\textmu}s intervals. We refer to the time axis of this sequence of 130,000 CIRs as slow time. Its 5-kHz sampling rate gives a Nyquist frequency of 2.5~kHz.

\section{Scenario Generation and Evaluation Method}

\subsection{Vehicle Motion and Beam Steering}

At Shibuya Scramble Crossing in Tokyo, a bus crossed the line of sight between the gNB and the vehicle carrying the UE at about 17~s in the simulated drive. We used the same trajectories for all three configurations and modeled reflections and diffraction. Material and antenna parameters were based on 3GPP TR~38.901~\cite{TDLCDL}. We used RT to generate test inputs. The study did not compare the accuracy or speed of RT engines.

For FR1, we used band n77 at 4.01916~GHz, 30-kHz subcarrier spacing, and isotropic antennas. For FR2, we modeled band n257 at 27.94368~GHz with 120-kHz subcarrier spacing and an $8\times8$ array at the gNB. With UE-position beam steering (UE-pos), the beam pointed toward the known three-dimensional position of the UE on the moving vehicle. With strongest-path beam steering (AoD-best), it followed the angle of departure (AoD) of the strongest path. This idealized reference assumes perfect knowledge of the AoD and instantaneous steering. We included the array response in the model and replayed the resulting scalar CIR over the SISO link.

Fig.~\ref{fig3} shows the path gain before normalization or scaling, the power delay profile, and the Doppler power spectral density (DPSD). To compute the DPSD, we applied a short-time Fourier transform to each delay tap along the slow-time axis, using a 100-ms Hann window with a 10-ms hop. We then summed the spectral powers across delay taps.

\subsection{Traffic and Measurements}

RFDiorama applied time-varying CIRs to the downlink (DL) and uplink (UL) in all three configurations. We used iPerf to generate traffic in both directions simultaneously. In FR1, we offered 380~Mb/s on the DL and 120~Mb/s on the UL. In FR2, we sent User Datagram Protocol (UDP) traffic at offered loads of 200~Mb/s on the DL and 100~Mb/s on the UL.

The gNB logged key performance indicators (KPIs) once per second. We used only reports from periods of UE synchronization to compute statistics for reference signal received power (RSRP), modulation and coding scheme (MCS) index, and block error rate (BLER). We derived data rates from increments in the gNB's byte counters. These rates can differ from the offered load and application-layer goodput.

For each configuration, we used data recorded over ten consecutive replay cycles. At each one-second mark in the scenario, we calculated the median and interquartile range (IQR) of each KPI across cycles with valid observations. For Fig.~\ref{fig4}, we aligned the KPI traces for each configuration with the modeled path gain after data collection. We interpolated the FR1 summary curves onto the common 26-s time axis. This alignment allows comparison of trends at one-second resolution but cannot establish the delay between blockage and the radio's response.

We defined a sustained loss of synchronization as at least three consecutive seconds during which the gNB reported no synchronized UE. We counted these events and measured their durations directly from the original logs before alignment. A diagnosis of radio link failure would require additional protocol traces.

\section{Effects of Bus Blockage on the 5G Link}

\subsection{Depth and Duration of the Fade}

We averaged the modeled path gain in decibels over 10-ms intervals. For each configuration, we took the mean gain from 16 to 17~s as the reference. From 17 to 19~s, we measured the peak drop and the total time the gain was more than 20~dB below this reference.

In FR1, reflected and diffracted paths remained available. The peak drop was about 23~dB, and the time below the threshold totaled 0.29~s. In FR2, both strategies yielded a path gain of about $-49$~dB just before blockage. The peak drop was 75.6~dB with UE-pos and 34.2~dB with AoD-best, which allowed the beam to follow a non-line-of-sight path. The time below the threshold was nearly the same for both strategies (0.98 and 0.97~s, respectively).

\subsection{Link Adaptation in FR1}

\begin{figure}[!t]
\centering
\includegraphics[width=\columnwidth]{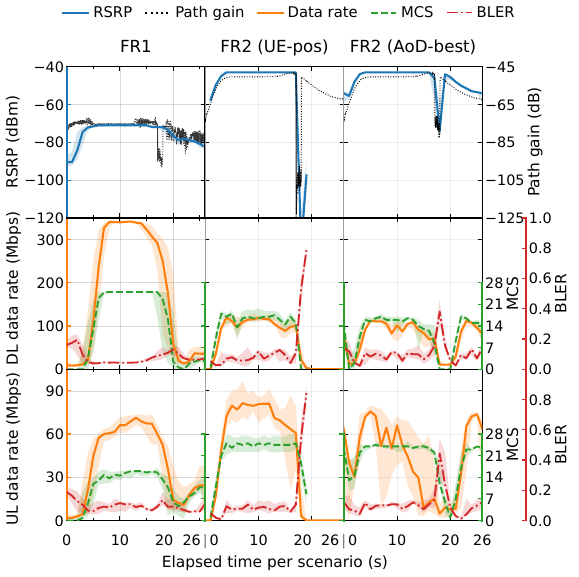}
\caption{Live 5G KPIs over ten cycles. Colored lines show medians and shaded bands span the 25th to 75th percentiles. Dotted black lines show 10-ms averages of modeled path gain. Gaps indicate missing observations. At 18~s, the median RSRP for UE-pos ($-135$~dBm, four valid observations) is below the plotted range.}
\label{fig4}
\end{figure}

Fig.~\ref{fig4} compares the modeled path gain with the measured KPIs. RSRP measures received power on the downlink. The path gain provides a reference for changes in propagation before scaling for RF replay.

From 8 to 14~s, the FR1 DL rate was about 340~Mb/s, the DL MCS index was 25, and the DL BLER was close to 0.04. The UL rate was about 60--70~Mb/s. The 0.29-s fade was barely visible in the one-second RSRP reports. At 21--24~s, median RSRP was within 9~dB of its earlier level, yet the median DL MCS index had fallen to 0--3 and the median DL rate to 13--37~Mb/s.

Several delayed components appear in Fig.~\ref{fig3} during this interval, and the Doppler spectrum broadens. Replaying only the power envelope would omit both effects. CIR replay preserves the delay and Doppler structure to which the receiver must adapt.

\subsection{Synchronization and Data Rates in FR2}

With UE-pos, the median DL and UL rates across all observations from 5 through 15~s were 111 and 78~Mb/s, respectively. The median DL MCS index was 17. Near blockage, the BLER rose and the MCS index fell in both directions. At 19~s, the median DL BLER reached 0.79 among the six cycles with valid reports. At 20~s, none of the ten cycles had a synchronized UE report.

Although the modeled gain fell by more than 20~dB for about 1~s, the gNB recorded 7--10 consecutive seconds without a synchronized UE in each of the ten UE-pos cycles.

With AoD-best, only two cycles met the same criterion for sustained loss of synchronization, with durations of 7 and 9~s. Across the ten cycles, the median DL rate fell to 10--11~Mb/s at 18--20~s. At 19~s, median RSRP had returned to $-44$~dBm while the median DL MCS index was still zero. By 23~s, the median DL rate had recovered to 112~Mb/s.

\subsection{Variation Across Replays}

From 5 through 15~s, both FR2 configurations had nearly identical modeled path gains, a median RSRP of $-43$~dBm, and a median UL MCS index of 24. Median UL BLERs were 0.082 for UE-pos and 0.102 for AoD-best. The median UL rate was 78~Mb/s with UE-pos and 56~Mb/s with AoD-best. This 22-Mb/s difference preceded the change in beam direction. Scheduler and retransmission logs could help explain it.

\section{Lessons for Testbed Design}

\textbf{Lesson 1---Define what counts as recovery.}
At 19~s with AoD-best (Fig.~\ref{fig4}), median RSRP was within 1~dB of its preblockage level, yet the median DL rate was only about one tenth of its earlier value of 106~Mb/s. For a service that requires a minimum data rate, measure how long the rate stays below that threshold. Record synchronization separately so that periods without valid power reports remain visible.

\textbf{Lesson 2---Separate scenario generation from real-time replay.}
The speed of offline ray tracing determines how soon a new scenario is ready. During replay, the FPGA must process a sample every 8.14~ns even though the CIR changes only every 200~{\textmu}s. Precomputing the CIRs lets us vary the detail of the propagation model without changing the timing of the live link.

\textbf{Lesson 3---Choose the tap count and update interval separately.}
Use the delay profile to choose how many taps to retain and the Doppler spectrum to set the update interval. In the Shibuya scenario, 24 of 376 taps retained more than 99\,\% of the CIR energy. A faster vehicle may require more frequent updates even if the delay profile changes little.

\textbf{Lesson 4---Report individual interruptions alongside medians.}
The median DL rate with AoD-best obscured two losses of synchronization lasting 7 and 9~s. Count events in each replay and report how many observations contribute to each median. We selected FR2 intervals with relatively stable traffic before blockage. Estimating outage probabilities requires a wider range of trials.

\textbf{Scope and next steps.} Our tests used precomputed CIRs, one gNB, and one UE. We plan to study how beam search time and estimation errors affect recovery by closing the loop with channel estimates from channel state information (CSI) reports and sounding reference signals (SRSs). A common clock for CIR updates and subsecond KPI reports would allow us to measure response delays.

Other extensions include multiuser scheduling and handover, calibration against field measurements, and model updates from live sensors. The FPGA delay memory also supports millisecond-scale delays for low Earth orbit satellite links.

\section{Conclusion}

Moving convolution from the OAI host to an external FPGA extended OWDT to radios that provide no access to baseband samples. This allowed us to test a commercial UE in FR1. In FR2, the 200-{\textmu}s CIR update interval let us represent Doppler shifts in the 28-GHz scenario that the original 100-ms interval could not resolve.

The two FR2 beam steering strategies produced nearly identical fade durations at the 20-dB threshold. Yet the gNB reported at least 3~s without synchronization in all ten UE-pos replays and only two AoD-best replays.

Before field trials, engineers can replay the same vehicle trajectories to compare beam steering strategies. For each strategy, they can measure how often the link loses synchronization and how long the data rate stays below the minimum required by a service.

\section*{Acknowledgment}
The authors used OpenAI's ChatGPT to revise the abstract and Sections I--VI,
to assist with the numerical analysis in Sections II and IV.

\bibliographystyle{IEEEtran}
\bibliography{reference}

\end{document}